\pdfoutput=1
\documentclass[preprint,12pt]{elsarticle}
\usepackage[T1]{fontenc}
\usepackage{lmodern}
\usepackage{amsmath,amssymb,amsthm}
\usepackage[hidelinks]{hyperref}
\hypersetup{
  pdftitle={Universality of Unrestricted Cap Set Expressions},
  pdfauthor={Tomasz Kazana},
  pdfkeywords={formal languages, cap set expressions, universality, decidability, subtype entailment}
}
\newtheorem{theorem}{Theorem}
\newtheorem{lemma}{Lemma}
\newtheorem{corollary}{Corollary}
\theoremstyle{definition}
\newtheorem*{example}{Example}
\newcommand{\Pref}{\operatorname{Pref}}
\newcommand{\Ray}{\mathcal{R}}
\newcommand{\eps}{\varepsilon}
\makeatletter
\def\ps@pprintTitle{\let\@oddhead\@empty \let\@evenhead\@empty
  \def\@oddfoot{\hfil\thepage\hfil}\let\@evenfoot\@oddfoot}
\makeatother

\begin{document}

\begin{frontmatter}

\title{Universality of Unrestricted Cap Set Expressions}

\author[uw]{Tomasz Kazana\corref{cor1}}
\ead{tkazana@mimuw.edu.pl}
\cortext[cor1]{Corresponding author.}
\affiliation[uw]{organization={Faculty of Mathematics, Informatics and Mechanics,
    University of Warsaw},
  addressline={ul.\ Banacha 2},
  postcode={02-097},
  city={Warsaw},
  country={Poland}}

\begin{abstract}
A cap set expression is a finite union $\bigcup_i M_i L_i^\circ$, where
$M_i,L_i$ are regular and $L^\circ$ consists of the prefixes of powers of
individual words in $L$. Niehren and Priesnitz introduced these expressions in
2001 and reduced non-structural subtype entailment to universality of a
restricted class of them. They left open whether the restrictions affect the
universality problem. We show that they do not affect its decidability.
Universality of an arbitrary cap set expression reduces effectively to
universality of a single restricted expression over the same alphabet. Together
with a recent result of Sato on the restricted class, this implies that
universality is decidable for all cap set expressions.
\end{abstract}

\begin{keyword}
formal languages \sep cap set expressions \sep universality \sep decidability
\sep subtype entailment
\end{keyword}

\end{frontmatter}

\section{Introduction}

In 2001, Niehren and Priesnitz related non-structural subtype entailment
to universality for a restricted class of cap automata~\cite{NP}. They
conjectured that the restrictions do not really restrict the universality
problem, but could not prove it~\cite[Section~10]{NP}.
By~\cite[Propositions~2 and~15]{NP}, the question can be stated for
expressions instead of automata, as follows.

Let $\Sigma$ be a finite alphabet, let $\eps$ be the empty word, and let
$\preceq$ denote the prefix relation. The \emph{cap} $L^\circ$ of a language
$L\subseteq\Sigma^*$ consists of the words $w\preceq u^n$ with $u\in L$ and
$n\ge 0$. A \emph{cap set expression} is a finite union
$E=\bigcup_{i=1}^k M_iL_i^\circ$ with regular $M_i,L_i$. It is
\emph{universal} if $E=\Sigma^*$.\footnote{In my 2007 master's
thesis~\cite{K}, I showed how to decide a related question, namely whether
every word $w$ has a \emph{cycle} $u$ in a given regular language $L$, meaning
$u\preceq w\preceq u^n$ for some $n\ge 1$.}
Write $\Pref(L)$ for the prefix closure of $L$. The \emph{restricted}
expressions~\cite[Definition~4]{NP} are finite unions of terms $\Pref(AB^\circ)$
and $C\Sigma^*$ with regular $A,B,C$, where every term $\Pref(AB^\circ)$ with
$B\ne\{\eps\}$ satisfies the \emph{shuffle condition}:
$\pi\Sigma^*\subseteq A$ whenever $\pi\in A\cap AB$.

The questions of~\cite{NP} were taken up again in 2026. Sato proved that
universality of restricted expressions is decidable, even without the shuffle
condition~\cite[Remark~4.2 and Theorem~6.25]{S}. Together with the reduction
of~\cite{NP}, this shows that non-structural subtype entailment is decidable.
Henglein et al.\ proved by a different method, which does not use cap set
expressions, that this entailment problem is coNEXPTIME-complete for a binary
constructor~\cite{H}. Their result does not transfer back to cap set
expressions, because the converse reduction claimed in~\cite[Proposition~16]{NP}
has a counterexample~\cite[Appendix~D]{H}. Both papers are unpublished drafts
with Lean formalizations of their decision procedures. Neither covers
unrestricted expressions.

Sato's test does not apply directly to unrestricted expressions, because taking
the outer prefix closure can change the answer. For example, over
$\Sigma=\{a,b\}$ the expression $(\Sigma^*b)\{a\}^\circ$ contains exactly the
words with a $b$, but its prefix closure is universal, since $w\preceq wb$.

\paragraph{Use of AI}
I proposed the general approach to this problem. Working from that idea, ChatGPT
with the model GPT-6.2 Astra (OpenAI) generated the reduction and its original
proof (\href{https://arxiv.org/abs/2612.07102v1}{arXiv:2612.07102v1}). The
simplified proof in Section~\ref{sec:proof} was suggested by Claude Opus~5.6
(Anthropic). I have checked every step of it.

\section{Main result}

\begin{theorem}[Alphabet-preserving reduction]\label{thm:main}
Given a cap set expression $E=\bigcup_i M_iL_i^\circ$ over $\Sigma$, specified
by finite automata for the $M_i,L_i$, one can construct a restricted cap set
expression $F$ over $\Sigma$ such that
\[
                E=\Sigma^*\quad\Longleftrightarrow\quad F=\Sigma^* .
\]
\end{theorem}

The construction is explicit. It uses neither the results of 2026 mentioned above
nor any other decision procedure for cap set expressions. We do not claim that it
runs in polynomial time. Sato's theorem is needed only for the following
consequence.

\begin{corollary}\label{cor:decision}
Universality of cap set expressions is decidable.
\end{corollary}

\begin{proof}
Construct $F$ by Theorem~\ref{thm:main} and run Sato's decision
procedure~\cite[Theorem~6.25]{S} on $F$.
\end{proof}

\section{Proof of Theorem~\ref*{thm:main}}\label{sec:proof}

We replace a prefix $x$ of a least counterexample $xz$ by a smaller word. This
confines $z$ to the prefixes of finitely many computable periodic words
(Lemma~\ref{lem:least}). What remains is a test that involves only those words
of $M_i$ that end before the end of $x$. Such a test can be written as a
restricted expression (Lemma~\ref{lem:terms}).

\subsection{Periodic continuations}

Discard all terms with $L_i=\varnothing$. For $u\ne\eps$ write
$u^\omega=uuu\cdots$. For a set $X$ of finite or infinite words let $\Pref(X)$
be the set of finite prefixes of its elements, and write $\Pref(\alpha)$ for
$\Pref(\{\alpha\})$. For $y\ne\eps$ we have
\begin{equation}\label{eq:cap}
  y\in L_i^\circ\quad\Longleftrightarrow\quad
  y\preceq u^\omega\ \text{for some nonempty } u\in L_i .
\end{equation}
If $|y|\le|u|$, this means that $y\in\Pref(L_i)$. Otherwise $u$ is one of the
finitely many proper prefixes of $y$. Hence membership of a given word in
$L_i^\circ$, and therefore in $E$, is decidable.

Form the regular language $G=\bigcup_i M_i\Pref(L_i)$. Clearly
$M_i\subseteq G\subseteq E$ for every $i$. Let $D$ be the product of complete
deterministic finite automata for $G$ and all the $M_i$, and write $[x]$ for
the state of $D$ after reading $x$. For a state $q=[x]$ put
\[
  M_{i,q}=\{b\mid xb\in M_i\},\qquad E_q=\bigcup_i M_{i,q}L_i^\circ .
\]
These languages depend only on $q$ and not on the choice of $x$.

For $x\notin G$ let $\Ray(x)$ be the set of all infinite words $\beta$ for
which there are an index $i$, a factorization $x=ay$ with $a\in M_i$, and a
nonempty word $u\in L_i$ such that $y\beta=u^\omega$. In this situation
$|u|<|y|$, since otherwise $y\preceq u$ and $x\in G$. Thus $u$ is a proper
prefix of $y$, and $\Ray(x)$ is a finite computable set. Each of its elements
has the form $v^\omega$, where $v$ is a cyclic rotation of $u$.

\begin{lemma}\label{lem:residual}
For every $x\notin G$, the left quotient $x^{-1}E=\{z\mid xz\in E\}$ satisfies
\begin{equation}\label{eq:residual}
  x^{-1}E=E_{[x]}\cup\Pref(\Ray(x)).
\end{equation}
\end{lemma}

\begin{proof}
We have $xz\in E$ if and only if $xz=ac$ with $a\in M_i$ and $c\in L_i^\circ$
for some $i$. Such a factorization with $|a|\ge|x|$ exists if and only if
$z\in E_{[x]}$. A factorization with $|a|<|x|$ means that $x=ay$ with
$a\in M_i$, $y\ne\eps$ and $yz\in L_i^\circ$. By~\eqref{eq:cap}, the last
condition says that $yz\preceq u^\omega$ for some nonempty $u\in L_i$, that is,
$z\preceq\beta$ for the word $\beta$ with $y\beta=u^\omega$.
\end{proof}

Sato also uses finitely many periodic continuations~\cite[Lemma~5.11]{S}. The
term $E_{[x]}$ has no counterpart there. It accounts for the words of $M_i$ that
end at or after the end of $x$.

\subsection{A least counterexample}

Order $\Sigma^*$ by length and, within the same length, lexicographically. This
is a well-order, and $u<v$ implies $uz<vz$. For each state $q$ of $D$ that is
reached by a word outside $G$, let $h_q$ be the least word with $[h_q]=q$.
Then $h_q\notin G$, because $[x]$ determines whether $x\in G$. Let $H$ be the
finite set of all these words $h_q$. Let $K$ be the set of prefix-minimal words
outside $G\cup H$, that is, of the words $x\notin G\cup H$ whose proper prefixes
all belong to $G\cup H$. The language $K$ is regular, and every word outside
$G\cup H$ has a prefix in $K$. Moreover, $K$ is \emph{prefix-free}, meaning that
no member is a proper prefix of another. For each $q$ as above put
\[
  Z_q=\Pref(\Ray(h_q))\setminus E_q .
\]

\begin{lemma}\label{lem:least}
Suppose that $H\subseteq E$. Then $E=\Sigma^*$ if and only if
\begin{equation}\label{eq:test}
  Z_{[x]}\subseteq\Pref(\Ray(x))\qquad\text{for every } x\in K .
\end{equation}
\end{lemma}

\begin{proof}
If $E=\Sigma^*$, then $E_{[x]}\cup\Pref(\Ray(x))=\Sigma^*$ for every $x\in K$
by~\eqref{eq:residual}, and \eqref{eq:test} follows because $Z_{[x]}$ is
disjoint from $E_{[x]}$.

If $E\ne\Sigma^*$, let $w$ be the least word outside $E$. Since
$w\notin G\cup H$, we can write $w=xz$ with $x\in K$. Put $q=[x]$.
By~\eqref{eq:residual}, $z\notin E_q$ and $z\notin\Pref(\Ray(x))$. Now $h_q<x$,
because $x\notin H$. Hence $h_qz<w$, and so $h_qz\in E$. Apply
\eqref{eq:residual} again, this time to $h_q$. The term $E_q$ is the same, so
$z\in\Pref(\Ray(h_q))$. Thus $z\in Z_q$, and \eqref{eq:test} fails for~$x$.
\end{proof}

\begin{example}
Let $\Sigma=\{0,1\}$ and $E=(0^*1)^\circ\cup(\Sigma^*\setminus Y)\{\eps\}^\circ$
with $Y=\{0^m10,\,0^m101\mid m\ge 1\}$. Then $G=\Sigma^*\setminus Y$. If the
automata are minimal, the words $0^m10$ with $m\ge1$ all lead to the same state
$q$, and $h_q=010$. Here $\Ray(0^m10)=\{(0^{m-1}10)^\omega\}$ and
$E_q=\Sigma^*\setminus\{\eps,1\}$, so $Z_q=\{\eps,1\}$. For $x=0010\in K$ we
have $1\notin\Pref((010)^\omega)$, and indeed $00101\notin E$. If $Y$ is
replaced by $\{0^m10\mid m\ge1\}$, then $Z_q=\{\eps\}$,
condition~\eqref{eq:test} holds, and $E$ is universal.
\end{example}

\begin{lemma}\label{lem:regular}
Each language $Z_q$ is effectively regular.
\end{lemma}

\begin{proof}
Since $\Ray(h_q)$ is finite, it suffices to find, for each
$\alpha=v^\omega$ in $\Ray(h_q)$, a regular language that coincides with $E_q$
on $\Pref(\alpha)$. Fix complete deterministic automata for the languages
$\Pref(L_i)$, and let each of them have at most $m$ states. Let $U_i$ be the
finite set of all $u\in L_i$ with $|u|<m|v|$. The language
\[
  \bigcup_i M_{i,q}\bigl(\Pref(L_i)\cup U_i^\circ\bigr)
\]
is regular, because the sets $U_i$ are finite, and it is contained in $E_q$. We
claim that it has the required property. Let $bc\preceq\alpha$ with
$b\in M_{i,q}$ and $c\in L_i^\circ\setminus\Pref(L_i)$. By~\eqref{eq:cap}, there
is a nonempty $u\in L_i$ with $c\preceq u^\omega$, and $u\preceq c$ because
$c\notin\Pref(L_i)$. We have to show that $|u|<m|v|$. The word $c$ is a prefix
of $r^\omega$ for some cyclic rotation $r$ of $v$. Two of the words
$r^0,r^1,\dots,r^m$ lead to the same state of the automaton for $\Pref(L_i)$,
so every state visited on $r^\omega$ is already visited on $r^m$. Since $c$ is
rejected, some prefix $c_0$ of $r^m$ is rejected as well. Both $u$ and $c_0$
are prefixes of $r^\omega$, and $c_0\not\preceq u$ because $u\in L_i$. Hence
$|u|<|c_0|\le m|v|$.
\end{proof}

\subsection{The restricted expression}

First test whether $H\subseteq E$. If not, then $E\ne\Sigma^*$, and we return
$F=\varnothing\Sigma^*$. Suppose from now on that $H\subseteq E$. The language
\[
  T=\{xz\mid x\in K,\ z\in Z_{[x]}\}=\bigcup_q\{x\in K\mid[x]=q\}\,Z_q
\]
is regular by Lemma~\ref{lem:regular}. Let $P$ be the set of proper prefixes of
words in $K$. Take a complete deterministic automaton for $K$ with initial state
$s_0$ and extended transition function $\delta$. For each $i$ and each ordered
pair of distinct states $p,t$ put
\[
  A_{i,p}=\{a\in M_i\cap P\mid\delta(s_0,a)=p\},\qquad
  B_{i,p,t}=\{u\in L_i\mid\delta(p,u)=t\}.
\]
Finally, let
\[
  F=\bigl(\Sigma^*\setminus\Pref(T)\bigr)\Sigma^*\ \cup\ F',\qquad
  F'=\bigcup_{i,\,p\ne t}\Pref\bigl(A_{i,p}B_{i,p,t}^\circ\bigr).
\]
This is a restricted expression. The shuffle condition holds vacuously, since a
word in $A_{i,p}\cap A_{i,p}B_{i,p,t}$ would lead from $s_0$ both to $p$ and
to $t$. The states $p,t$ serve only this purpose. For
Corollary~\ref{cor:decision} the terms $\Pref((M_i\cap P)L_i^\circ)$ would do as
well, because Sato's test does not need the shuffle condition.

\begin{lemma}\label{lem:terms}
Let $x\in K$ and $z\in\Sigma^*$. Then $xz\in F'$ if and only if
$z\in\Pref(\Ray(x))$.
\end{lemma}

\begin{proof}
Suppose that $xz\preceq ac$ with $a\in A_{i,p}$ and $c\in B_{i,p,t}^\circ$. The
words $a$ and $x$ are prefixes of the same word. Since $a$ is a proper prefix of
a word in $K$ and $K$ is prefix-free, $x$ is not a prefix of $a$. Hence $x=ay$
with $y\ne\eps$, and $yz\preceq c$. Thus $yz\in L_i^\circ$, and
by~\eqref{eq:cap} we have $yz\preceq u^\omega$ for some nonempty $u\in L_i$.
This means that $z\preceq\beta$ for some $\beta\in\Ray(x)$.

Conversely, let $z\preceq\beta\in\Ray(x)$, and take $x=ay$, $a\in M_i$ and
$u\in L_i$ with $y\beta=u^\omega$. Since $0<|u|<|y|$, we can write $y=uy'$.
Both $y'$ and $y$ are prefixes of $u^\omega$, so $ay'$ is a proper prefix of
$ay=x$. Also $a\in P$. Let $p=\delta(s_0,a)$ and $t=\delta(p,u)$. If $p=t$, then
$ay'$ leads to the same state as $auy'=x$, and so $ay'\in K$, contrary to
prefix-freeness. Hence $p\ne t$, $a\in A_{i,p}$ and $u\in B_{i,p,t}$. Since
$yz\preceq u^\omega$, we obtain $xz=ayz\in A_{i,p}B_{i,p,t}^\circ\subseteq F'$.
\end{proof}

\begin{proof}[Completion of the proof of Theorem~\ref{thm:main}]
The set $\Sigma^*\setminus\Pref(T)$ is closed under appending letters, so it is
exactly the language of the first term of $F$. Hence $F=\Sigma^*$ if and only if
$\Pref(T)\subseteq F'$. Since $F'$ is prefix-closed, this is equivalent to
$T\subseteq F'$. By Lemma~\ref{lem:terms}, it is equivalent
to~\eqref{eq:test}, and by Lemma~\ref{lem:least} to $E=\Sigma^*$.
\end{proof}

\section*{Funding}

This research did not receive any specific grant from funding agencies in the
public, commercial, or not-for-profit sectors.

\section*{Declaration of generative AI and AI-assisted technologies in the
manuscript preparation process}

During the preparation of this work I used ChatGPT (GPT-6.2 Astra, OpenAI) and
Claude (Claude Opus~5.6, Anthropic) to obtain the proof, as described in the
introduction, and to draft and revise the text. I then reviewed and edited the
content as needed, and I take full responsibility for the content of the
published article.

\end{document}